\documentclass{article}
\usepackage{spconf,amsmath,amssymb,graphicx}
\usepackage{booktabs,multirow,siunitx}
\usepackage{xcolor}
\usepackage{url}
\usepackage{verbatim}
\usepackage[hidelinks]{hyperref}
\newcommand{\sz}[2]{(#1$\times$#2)}   
\newcommand{\best}[1]{\textbf{#1}}
\newcommand{\sig}{$^{\ast}$}           

\title{SNAP-BBDM: Surface-Guided Native-Resolution Anchored Patching for\\
Brownian Bridge OCT-to-OCTA Translation}

\name{Ramisa Farha$^{1}$, Sadia Siraz$^{1}$, Rashadul Badhon$^{1}$, Minhaj Alam$^{1}$, Shahed Mohammed$^{1}$\thanks{Corresponding authors: Minhaj Alam (minhaj.alam@charlotte.edu) and Shahed Mohammed (s.mohammed@charlotte.edu)}}
\address{$^{1}$Department of Electrical and Computer Engineering, \\University of North Carolina at Charlotte, Charlotte, NC, USA}
\begin{document}
\ninept
\maketitle
\raggedbottom

\begin{abstract}
Optical coherence tomography angiography~(OCTA) provides \textit{in~vivo}, dye-free, depth-resolved, high-resolution imaging of the retinal microvasculature but requires repeated optical coherence \mbox{tomography}~(OCT) acquisitions and dedicated hardware. OCT-to-OCTA translation offers a potentially faster and more \mbox{accessible} approach for estimating retinal microvascular patterns from a single structural OCT volume. Our prior OCT-to-OCTA \mbox{translation} work based on the Brownian bridge \mbox{diffusion} model~(BBDM) generated clinically relevant vascular features with higher fidelity and fewer hallucinated structures than \mbox{earlier} \mbox{generative} approaches. However, our previous implementation \mbox{resized} rectangular OCT B-scans to a fixed square input, distorting their aspect ratio and reducing \hbox{spatial} detail through \mbox{downsampling}. Here, we introduce SNAP-BBDM (surface-guided native-resolution anchored patching for BBDM), an \mbox{automated} patch-based \mbox{approach} that preserves OCT spatial \mbox{resolution.} The retinal surface is first \mbox{detected} in each OCT B-scan to anchor patch placement. Then, an \mbox{anatomically} informative square patch is automatically positioned to handle retinal surface tilt without resizing or flattening. We evaluate SNAP-BBDM on the publicly available OCTA-500 dataset against input strategies that resize full B-scans or divide them into two or four vertical strips before resizing. Across 50 test eyes, evaluation of \mbox{reconstructed} volumes within a common retinal window showed \mbox{improved} \mbox{vascular} \mbox{preservation} with native-resolution cropping. Compared with full-image resizing, SNAP-BBDM improved \mbox{capillary} and large-vessel Dice scores by 18\% and 25\%, respectively, reduced vessel-density error by 43\%, and decreased the magnitude of mean caliber bias by 96\% (all $p<0.05$), despite achieving a lower structural similarity index (SSIM). These findings highlight the importance of preserving native spatial resolution and of evaluating vessel overlap and quantitative biomarkers.
\end{abstract}
\begin{figure*}[!t]
\centering
\includegraphics[width=0.95\textwidth, trim={0in 0.05in 0in 0.1in}, clip]{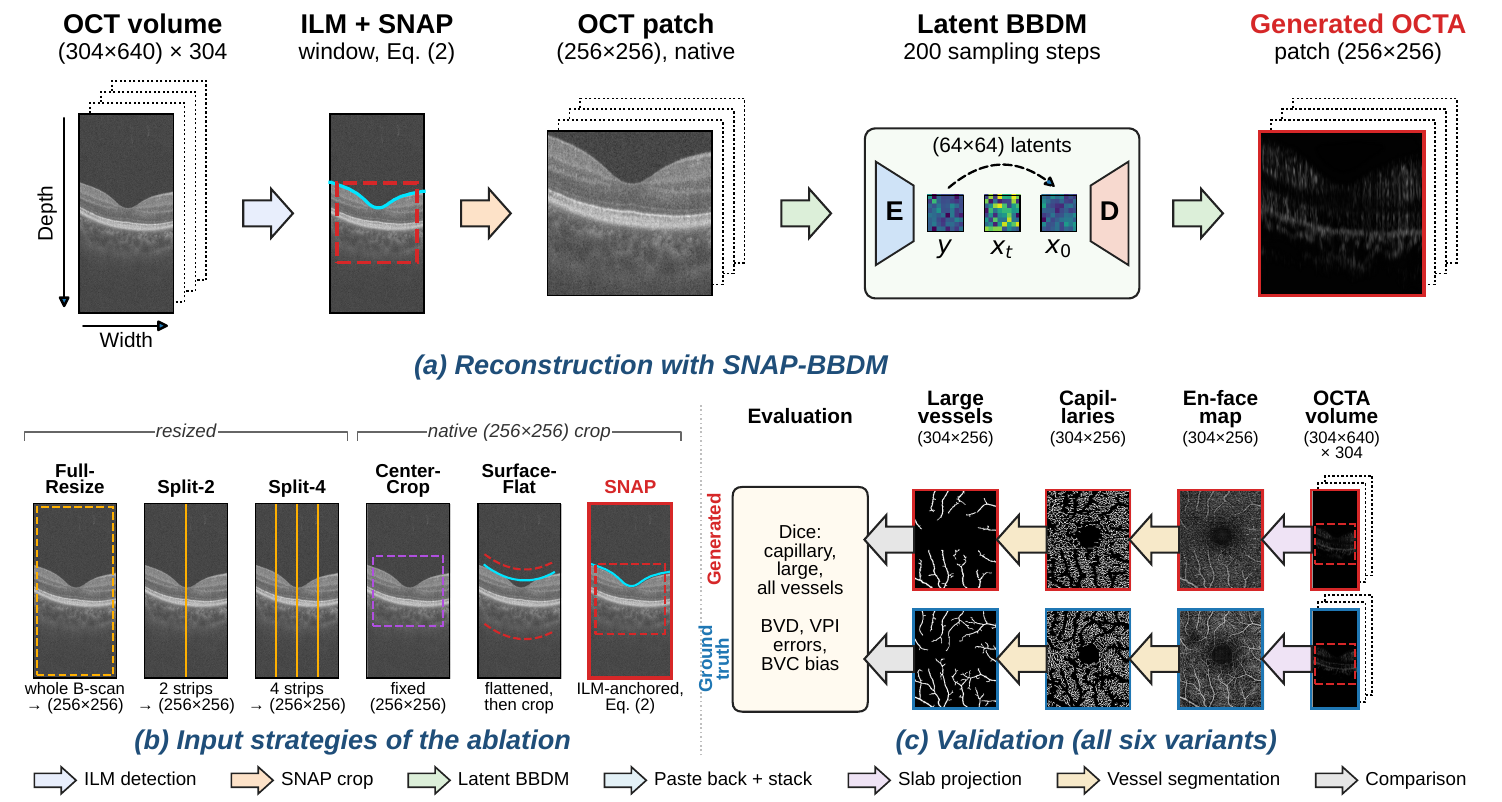}
\caption{Overview. (a) Reconstruction with SNAP-BBDM: the ILM (cyan) is detected
in each OCT B-scan \sz{304}{640}, a native \sz{256}{256} window (red) is
placed by Eq.~\eqref{eq:y0}, and a latent BBDM translates the OCT patch into an
OCTA patch \sz{256}{256}. (b) The six input strategies of the ablation on the
same B-scan: Full-Resize, Split-2 and Split-4 resize the B-scan or its strips
(orange) to \sz{256}{256}; Center-Crop (purple), Surface-Flat and SNAP cut a
native \sz{256}{256} window. (c) Validation, identical for all six variants:
the generated (red) and ground-truth (blue) OCTA volumes are projected into
en-face maps \sz{304}{256}, from which capillaries and large vessels are
segmented and compared.}
\label{fig:method}
\vspace{-0.2in}
\end{figure*}
\vspace{-0.1in}
\section{Introduction}
\label{sec:intro}
\vspace{-0.1in}
Optical coherence tomography (OCT) angiography (OCTA) enables \emph{in~vivo}, depth-resolved visualization of the retinal microvasculature, \mbox{allowing} detection of subtle vascular alterations associated with retinal pathology~\cite{le2023comparative}. Beyond static imaging, dynamic OCTA can capture flow changes associated with transient hemodynamics~\cite{Son2018}. OCTA derives vascular contrast from the decorrelation of the OCT signal between repeated B-scans acquired at the same location. However, these repeated acquisitions prolong scanning, increase susceptibility to eye-motion artifacts, and limit the \mbox{temporal} \mbox{resolution} of dynamic OCTA, restricting both static and dynamic OCTA to a subset of clinical OCT systems.\par

To address these limitations, OCT-to-OCTA translation methods train generative neural networks to synthesize OCTA images from a single structural OCT volume, potentially reducing acquisition time and expanding access to vascular imaging~\cite{lee2019flow}. Recent approaches use volumetric translation with auxiliary guidance: TransPro~\cite{li2024transpro} uses a 3D generative adversarial network (GAN) guided by 2D projection-map translation and vessel segmentation models; XOCT~\cite{khosravi2025xoct} adds cross-dimensional supervision from layer-wise en-face projections; and MuTri~\cite{chen2025mutri} learns the mapping in a discrete latent space using pretrained vector-quantized autoencoders. \mbox{However}, GAN-based methods can suffer from training instability, mode collapse, and hallucinated structures.\par

Our prior work applied a Brownian bridge diffusion model (BBDM) to OCT-to-OCTA translation, producing fewer \mbox{hallucinated} structures and demonstrating greater training stability than GAN-based baselines~\cite{badhon2025diffusion}. However, BBDMs are typically trained at a fixed square resolution to satisfy the downsampling constraints of the autoencoder and U-Net and to bound the memory cost of self-attention; non-square B-scans are therefore commonly resized to a square~\cite{badhon2025diffusion}.  Retinal capillaries are only 5--8\,\si{\micro\metre} in diameter and span a few OCT pixels, so downsampling and aspect-ratio changes may distort them anisotropically. Native-resolution patching avoids this interpolation, but to our knowledge, it has not been studied for OCT-to-OCTA translation, and a fixed patch may miss part of the retina when its position or tilt changes. Moreover, OCT-to-OCTA models can achieve competitive structural similarity index measure (SSIM) while performing poorly on vessel-level measures~\cite{chertok2026defense}, so the effect of input preparation must be judged by vessel agreement rather than image similarity alone.\par

In this work, we propose SNAP-BBDM, which accommodates the fixed square input of a latent BBDM through cropping rather than resizing. Surface-guided native-resolution anchored patching (SNAP) detects the inner limiting membrane (ILM) in each B-scan and automatically positions a square window over the inner retina at the original pixel spacing, without resizing, flattening, or modifying the diffusion architecture. To our knowledge, this is the first controlled comparison of how full-image resizing, strip-wise resizing, fixed cropping, flattening, and surface-guided cropping affect fine vascular detail preservation in OCT-to-OCTA translation, using the same model architecture across all strategies. We evaluate all strategies on 50 fully generated \mbox{OCTA-500} test eyes using \mbox{capillary} and large-vessel Dice scores, clinical vessel metrics, and Holm-corrected paired tests. The results show that preserving native resolution is particularly important for capillary preservation: SNAP-BBDM significantly outperforms all resizing strategies in capillary Dice while performing comparably to fixed and flattened native-resolution crops.

\vspace{-0.15in}
\section{Method}
\label{sec:method}

\subsection{OCT-to-OCTA translation} An OCT B-scan shows tissue reflectivity,
whereas the co-registered OCTA B-scan shows motion contrast from flowing blood,
obtained from repeated scans. Translation learns a mapping from a structural OCT
B-scan to its OCTA B-scan from paired training data, so that vessels must be
inferred from structural cues such as vessel walls, shadows and the layer
in which they lie~\cite{lee2019flow,badhon2025diffusion}. The generated
B-scans of an eye are then stacked and projected into en-face maps, the view in
which OCTA is read clinically. SNAP-BBDM (Fig.~\ref{fig:method}a) performs this
translation with a latent Brownian bridge diffusion model~\cite{li2023bbdm}
and an anatomy-guided input patch.
\vspace{-0.1in}
\subsection{SNAP-BBDM}
\textbf{Latent BBDM.} We use a latent BBDM~\cite{li2023bbdm}, where a pretrained vector-quantized generative adversarial network (VQGAN) encodes the OCT input and OCTA target, both \sz{256}{256}, into \sz{64}{64} latents $y$ and $x_0$, respectively. Unlike standard diffusion, which starts from pure noise, the Brownian bridge connects the OCTA latent $x_0$ to the OCT latent $y$, conditioning generation on the input anatomy:
\begin{equation}
x_t=(1-m_t)\,x_0+m_t\,y+\sqrt{\delta_t}\,\epsilon,
\end{equation}
where $x_t$ is the latent at step $t$ ($T=1000$), $m_t=t/T$ is the mixing weight, $\delta_t=2s(m_t-m_t^2)$ is the bridge variance with scale $s=1$, and $\epsilon\sim\mathcal{N}(0,I)$ is Gaussian noise. A U-Net is trained to predict $x_t-x_0$; during inference, it reverses the bridge from the OCT latent $y$ toward the OCTA latent in 200 steps, which the VQGAN decodes into a \sz{256}{256} OCTA patch.

\noindent\textbf{SNAP.}\label{sec:snap} SNAP extracts a native-resolution \sz{256}{256} window over the inner retina (red window in Fig.~\ref{fig:method}a). \emph{ILM detection:} Each OCT B-scan is Gaussian-smoothed ($\sigma=3$ pixels). Retinal tissue is identified using the threshold $b+0.15(h-b)$, where $b$ is the median intensity and $h$ is the 99.5th intensity percentile. A $5\times5$ morphological opening removes noise, and the largest connected region is retained. For each column $c$, the ILM position $s(c)$ is defined as the first tissue pixel for which at least 90\% of the following 15-row window contains tissue. Columns with no such pixel are excluded, and the boundary is median-filtered over nine columns; detection fails if fewer than 20 of the central columns 24--279 remain, which occurred for no evaluated B-scan. \emph{Window placement:} Within these columns, $y_{\min}$ and $y_{\max}$ denote the 5th and 95th percentiles of $s(c)$, respectively, and $y_{\mathrm{mid}}$ is their rounded mean. The window's top row is defined as
\begin{equation}
y_0=\operatorname{clip}\!\Big(\max\big(\mathrm{round}(y_{\min})-10,\;
y_{\mathrm{mid}}-128\big),\;0,\;384\Big).
\label{eq:y0}
\end{equation}
The first term provides a 10-pixel margin above the upper ILM estimate, while the second adjusts the window position for strongly tilted retinas; clipping keeps the window within the image. The window (rows $y_0$ to $y_0+255$, columns 24--279) is extracted from the OCT input and OCTA target without resizing or flattening, preserving the original pixel locations. Across 50 test OCT volumes, SNAP retained an average of 99.8\% (minimum 91.2\%) of the OCTA signal.
\vspace{-0.25in}
\subsection{Ablation}
SNAP combines native-resolution cropping with retinal surface-guided placement. To assess their effects, we compare six input strategies (Fig.~\ref{fig:method}b). Full-Resize, Split-2, and Split-4 resize the entire B-scan or its two or four strips to \sz{256}{256}, with outputs resized back to the original dimensions. Center-Crop, Surface-Flat, and SNAP avoid resizing. Center-Crop uses a fixed window without surface detection, while Surface-Flat shifts each column according to a quadratic ILM fit before cropping.
\vspace{-0.1in}
\subsection{Experimental setup}
\label{sec:exp}
\textbf{Dataset.} We use the 3\,mm OCTA-500 subset~\cite{li2024octa500}:
200 subjects (one eye each), with 304 paired structural OCT and OCTA B-scans
per eye, each \sz{304}{640} (width$\times$depth; $\SI{9.9}{\micro\metre}$ lateral and
$\SI{3.1}{\micro\metre}$ axial pixel spacing). Subjects are divided into
disjoint training (140), validation (10), and test (50) sets, avoiding
subject leakage. To reduce redundant neighboring slices, every fourth
B-scan of a training eye is used (10{,}640 B-scans). For the full-eye en-face analysis, all 304 B-scans of every test eye are generated by each variant (15{,}200 B-scans per variant).

\noindent\textbf{Implementation.} All six ablation models use a pretrained VQGAN autoencoder, a U-Net with 128 base channels and an $\ell_1$ loss, trained with Adam (learning rate $10^{-4}$, plateau decay by 0.5), batch size 1 with 4-step gradient accumulation and an exponential moving average (decay 0.995) for 85{,}120 iterations (8 epochs; 4 and 2 epochs for Split-2 and Split-4, which have two and four patches per B-scan) on one NVIDIA GTX 1080 Ti (11\,GB), about 9\,h per model.

\noindent\textbf{Evaluation protocol.}
All variants and the ground truth follow the same pipeline
(Fig.~\ref{fig:method}c), adapted from Badhon et al.~\cite{badhon2025diffusion}.
Each \mbox{output} is first mapped back to the \sz{304}{640} B-scan, and the SNAP
window \sz{256}{256} is cut from every prediction and from the real OCTA, so
all variants are scored on the same pixels. For each of the 50 test eyes, every
variant generates all 304 B-scans (each sampling job with its own random seed,
so neighboring B-scans receive independent diffusion noise), which are stacked
into a volume (304$\times$256$\times$256) and projected into an en-face map
\sz{304}{256} by averaging each A-scan from the ILM, detected on the real OCT,
to 75 pixels below it. This depth best matches the official OCTA-500 maps of
the inner retina (ILM to outer plexiform layer; Pearson's $r=0.900$) and was
chosen on real OCTA only. Vessels are segmented as in~\cite{badhon2025diffusion}
with a Frangi filter~\cite{frangi1998} ($\sigma=1$ pixel) and Otsu threshold;
large vessels use a multi-scale Frangi filter ($\sigma\in\{2,3,4\}$ pixels) with
hysteresis thresholds, and capillaries are the vessel pixels outside the dilated
large-vessel mask.

\noindent\textbf{Evaluation metrics and statistics.}
For each eye, the predicted vessel mask $P$ is compared with the reference OCTA mask $G$ using $\mathrm{Dice}=2|P\cap G|/(|P|+|G|)$ for capillaries and large vessels. Following~\cite{badhon2025diffusion}, we also report blood vessel density (BVD) and vessel perimeter index (VPI) errors and signed blood vessel caliber (BVC) bias. SSIM is computed on the stacked volume. The fine-detail ratio
$R_{\mathrm{hf}}=\|\hat{Y}-K_\sigma*\hat{Y}\|_2^2/\|Y-K_\sigma*Y\|_2^2$
compares the high-frequency energy of generated ($\hat{Y}$) and reference ($Y$) OCTA after subtracting their Gaussian-smoothed components, where $K_\sigma$ is a Gaussian kernel with $\sigma=1.5$ pixels. A ratio of 1 indicates equal high-frequency energy, while values below or above 1 indicate reduced or excess high-frequency content, respectively. SNAP-BBDM is compared with each variant using paired Wilcoxon signed-rank tests across 50 eyes. For $R_{\mathrm{hf}}$, the test uses $|\log R_{\mathrm{hf}}|$ to quantify deviation from the ideal ratio of 1.

\section{Results}
\label{sec:results}
\begin{table*}[t]
\centering
\caption{Ablation study of the six input strategies on the 50 test eyes (mean $\pm$ std). Vessel
metrics on slab en-face maps \sz{304}{256}, SSIM and $R_{\mathrm{hf}}$ on the
stacked volume (304$\times$256$\times$256). $\uparrow$: higher is better;
$\downarrow$: lower is better; $\rightarrow0$ and $\rightarrow1$: closer to 0 or
1 is better (0 = no caliber bias, 1 = same high-frequency energy as the ground
truth). Errors are absolute deviations from the ground truth. BVC bias is the
mean predicted minus true vessel caliber (true caliber
22.255\,\si{\micro\metre}); its significance test uses the absolute error.
\sig: differs significantly from SNAP-BBDM (paired Wilcoxon, Holm-corrected
$p<0.05$). Best in bold.}
\label{tab:results}
\footnotesize
\setlength{\tabcolsep}{3pt}
\resizebox{0.85\textwidth}{!}{%
\begin{tabular}{lccccccc}
\toprule
& Capillary & Large-vessel & BVD err. & BVC bias & VPI err. & &\\
Input strategy & Dice $\uparrow$ & Dice $\uparrow$ & (\%) $\downarrow$ & (\si{\micro\metre}) $\rightarrow0$ & (\%) $\downarrow$ & SSIM $\uparrow$ & $R_{\mathrm{hf}}\rightarrow1$\\
\midrule
Full-Resize  & 0.245 $\pm$ 0.026\sig & 0.493 $\pm$ 0.081\sig & 6.537 $\pm$ 6.205\sig & $-$1.967 $\pm$ 0.238\sig & 6.524 $\pm$ 2.481\sig & 0.496 $\pm$ 0.035\sig & 0.227 $\pm$ 0.086\sig\\
Split-2      & 0.269 $\pm$ 0.028\sig & 0.580 $\pm$ 0.065\sig & 5.934 $\pm$ 3.722\sig & $-$0.439 $\pm$ 0.313\sig & 6.098 $\pm$ 2.228\sig & 0.531 $\pm$ 0.030\sig & 0.345 $\pm$ 0.133\sig\\
Split-4      & 0.275 $\pm$ 0.031\sig & 0.611 $\pm$ 0.079 & 4.369 $\pm$ 3.863 & \best{$-$0.041 $\pm$ 0.407} & 6.113 $\pm$ 2.412\sig & \best{0.537 $\pm$ 0.028}\sig & 0.405 $\pm$ 0.150\sig\\
Center-Crop  & \best{0.290 $\pm$ 0.031} & 0.609 $\pm$ 0.075 & 4.020 $\pm$ 4.044 & $-$0.097 $\pm$ 0.427 & 4.698 $\pm$ 2.093 & 0.477 $\pm$ 0.023\sig & 0.795 $\pm$ 0.269\\
Surface-Flat & \best{0.290 $\pm$ 0.030} & 0.612 $\pm$ 0.067 & 4.171 $\pm$ 3.734 & $-$0.161 $\pm$ 0.409 & \best{4.583 $\pm$ 1.912} & 0.462 $\pm$ 0.018\sig & \best{0.807 $\pm$ 0.289}\\
\midrule
SNAP-BBDM  & 0.289 $\pm$ 0.031 & \best{0.615 $\pm$ 0.069} & \best{3.727 $\pm$ 3.561} & $-$0.072 $\pm$ 0.466 & 4.761 $\pm$ 2.213 & 0.447 $\pm$ 0.022 & 0.780 $\pm$ 0.256\\
\bottomrule
\end{tabular}}
\vspace{-0.2in}
\end{table*}

\begin{figure}[t]
\centering
\includegraphics[width=\columnwidth]{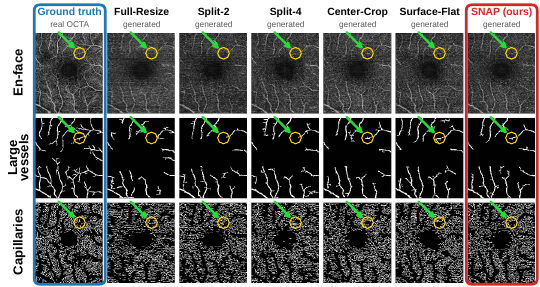}
\caption{Qualitative comparison for test eye 10451. Rows show \mbox{en-face} OCTA maps, large-vessel masks, and capillary masks; columns show reference OCTA (blue) and six input strategies, including SNAP-BBDM (red). Each tile contains \sz{304}{256} pixels. Arrows and circles highlight a vessel segment retained by all native-resolution crops but absent from all resizing variants.}
\label{fig:qual}
\end{figure}
Figure~\ref{fig:qual} compares translation results from each method for one test eye, together with the corresponding segmented large-vessel and capillary masks. The native-resolution methods preserved vessel structure better than the resizing strategies. In particular, every resizing strategy blurred the large vessel marked by the yellow circle, whereas the native-resolution crops retained it.

Table~\ref{tab:results} summarizes the quantitative comparison. The three native-resolution crops achieved capillary Dice scores of 0.289--0.290, compared with 0.245, 0.269, and 0.275 for Full-Resize, Split-2, and Split-4, respectively. SNAP-BBDM significantly outperformed all resizing strategies in capillary Dice ($p_{\mathrm{Holm}}<0.05$) and improved capillary and large-vessel Dice over Full-Resize by 18\% and 25\%, respectively. Large vessels were less sensitive to resizing. Split-4 matched the native crops in large-vessel Dice (0.611 versus 0.609--0.615) and vessel caliber, whereas Full-Resize and Split-2 performed significantly worse in capillary and large-vessel Dice, vessel-density error, and caliber bias. Center-Crop and Surface-Flat did not differ significantly from SNAP-BBDM in any vessel metric (all $p_{\mathrm{Holm}}\geq 0.05$).

Image-level metrics ranked the methods differently. The resizing strategies achieved the highest SSIM (0.496--0.537 versus 0.447 for SNAP-BBDM, the lowest of all methods). However, they retained far less high-frequency energy than the native crops ($R_{\mathrm{hf}}=0.227$--$0.405$ versus 0.780--0.807), suggesting that their higher SSIM reflects smoothing rather than more faithful vessel reconstruction.

\section{Discussion and Conclusion}
\label{sec:conclusion}
\noindent\textbf{Preserving native resolution and aspect ratio.} Keeping the
original pixels and aspect ratio mainly preserved the capillaries: every
resizing strategy, even the mildest (Split-4), lost capillary agreement, whereas large vessels were preserved under Split-4 but not under Split-2 or Full-Resize. 
Resizing averages fine capillaries with surrounding tissue before model inference, making accurate reconstruction more difficult; wider vessels are less affected by mild downsampling.

\noindent\textbf{Vessel fidelity versus SSIM.} The native crops gave better agreement
with vessel masks derived from the reference OCTA despite a lower SSIM.
Smoothing can improve image-level similarity while attenuating the fine
variations used to identify vessels; the high-frequency energy analysis is
consistent with this trade-off, although it does not by itself establish
correct vessel geometry. OCT-to-OCTA translation should therefore be evaluated
with vessel-level measures as well as conventional image
metrics~\cite{chertok2026defense}.

\noindent\textbf{Conclusion.}
To preserve fine vascular detail lost when rectangular OCT B-scans are resized to the square input of a latent BBDM, we proposed SNAP-BBDM, which extracts a native-resolution \sz{256}{256} patch anchored to the detected ILM without modifying the diffusion architecture. Across 50 fully generated test eyes, SNAP-BBDM improved capillary and large-vessel Dice by 18\% and 25\%, respectively, over full-image resizing, with near-zero mean vessel-caliber bias. All resizing strategies, including strip-wise resizing, showed lower capillary agreement than native-resolution crops, while SNAP-BBDM achieved similar vessel performance to fixed and flattened crops. Despite higher SSIM, resizing strategies showed poorer vessel agreement, highlighting the importance of vessel-level evaluation. However, the single-patch approach excludes regions outside the selected window, and capillary Dice remains relatively low. Future work will therefore explore overlapping patches with blending for full B-scan coverage and a physics-informed BBDM to improve capillary reconstruction.
\section{Compliance with Ethical Standards}
This research study was conducted retrospectively using human subject data
made available in open access by OCTA-500~\cite{li2024octa500}. Ethical
approval was not required, as confirmed by the license attached with the
open-access data.

\section{Acknowledgments}
This work was supported by NEI grants R21EY035271 (MA), R15EY035804 (MA), R01EY037828-01 (MA), and the University of North Carolina at Charlotte Startup Grant (SM). The authors declare no competing financial or non-financial interests. The authors used Claude (Anthropic) to check grammar and improve the manuscript's clarity. All edits were reviewed by the authors, who take full responsibility for the content.
\bibliographystyle{IEEEbib}
\bibliography{refs}

\end{document}